%% file: PBM_OIM_v5.tex
\documentclass[conference]{IEEEtran}
\usepackage{cite}
\usepackage{amsmath,amssymb,amsfonts}
\usepackage{graphicx}
\usepackage{textcomp}
\usepackage{xcolor}
\newcommand{\DHOIM}{DH--OIM+}
\usepackage{multirow}
\usepackage{hyperref}
\hypersetup{hidelinks}

\newcommand{\safeincludegraphics}[2][]{%
	\IfFileExists{#2}{\includegraphics[#1]{#2}}{%
		\fbox{\begin{minipage}[c][1.05in][c]{0.94\linewidth}\centering
				\footnotesize Figure file not supplied:\par\path{#2}
		\end{minipage}}%
	}%
}

\begin{document}
	
	\title{Beyond Energy Minimization: Harnessing Oscillator Ising Machines for Reusable Solution Portfolios in Frustrated Systems}
	
	\author{\IEEEauthorblockN{\"{O}mer \"{O}nder, Ayd\i n Cem Keser}
		\IEEEauthorblockA{Department of Physics, Bilkent University\\
			Ankara 06800, T\"{u}rkiye\\
			omer.onder@bilkent.edu.tr, aydin.keser@bilkent.edu.tr}}

    \IEEEspecialpapernotice{%
    \small
    This work has been submitted to the IEEE for possible publication. Copyright may be transferred without notice, after which this version may no longer be accessible.}
    
	\maketitle
	
	\begin{abstract}
	Energy minimization alone is often inadequate in frustrated physical systems and biological and social networks, where equally competitive configurations can satisfy different sets of interactions. When future priorities are unknown, a single solution commits to a particular compromise. A diverse portfolio permits selection according to new priorities without renewed optimization. Oscillator Ising machines offer a physics-based alternative to digital optimization, in which collective rearrangements emerge naturally from continuous phase dynamics rather than explicitly constructed collective updates. We investigate whether this mechanism also facilitates portfolio generation, using defect-healed selective oscillator annealing in planted-block and flock models and six empirical networks spanning politics and biological regulation. Oscillator annealing approaches or matches cluster-based optimization, reducing best-found disagreement by up to 43\% relative to single-spin Metropolis–Hastings (MH). Beyond energy minimization, we distinguish two complementary tasks: discovering distinct regions of the low-energy landscape and inexpensively generating additional configurations within them.  On epidermal growth factor receptor (EGFR) and macrophage regulatory networks, oscillator annealing produces 3,600 distinct configurations each at the common best-observed cost, compared with 62 and two for MH. In macrophage, we identify at least 1,205 distinct equal-energy regions inaccessible from archived MH solutions through zero-energy single-spin flips. There, neutral exploration cheaply enlarges MH portfolios, but even a tenfold increase in its exploration budget fails to match the utility of equally sized oscillator portfolios. Our findings motivate combining collective landscape exploration with inexpensive proliferation of competitive configurations for reusable solution portfolios in analog and neuromorphic computing.
	\end{abstract}
	
	
	\begin{figure*}[!t]
		\centering
		\includegraphics[width=\linewidth]{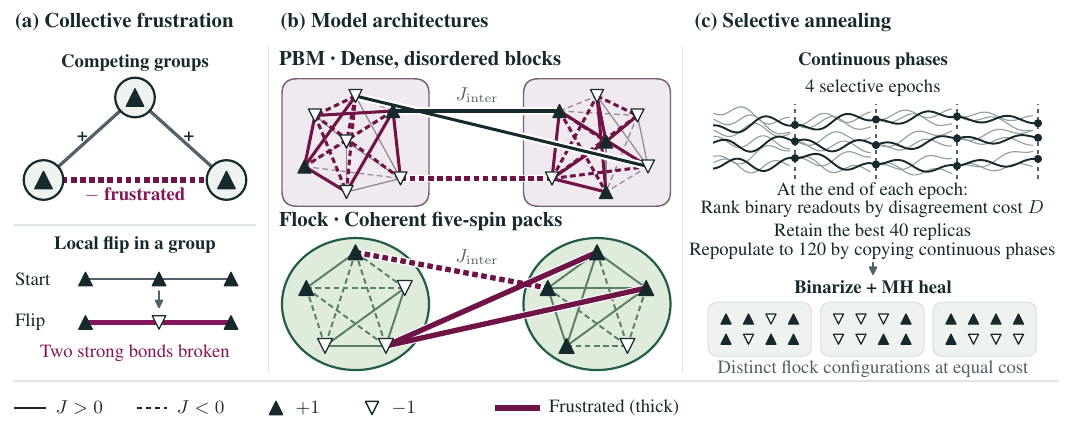}
		\caption{Collective frustration and selective oscillator annealing. (a) Competing interactions between groups and an example of a single-spin reversal that frustrates two strong bonds within a group. (b) Planted configurations (seed 025), showing seven spins per PBM block and two complete flock packs. Solid and dashed links denote positive and negative couplings, respectively; thick magenta links indicate frustrated interactions. (c) Schematic oscillator phase trajectories. At the end of each epoch, replicas are ranked by their binary readout costs, and the 40 best replicas are used to repopulate the ensemble of 120 by copying their continuous phases. Binarization and MH defect healing follow the final epoch. Each tile shows eight packs from one of three distinct flock configurations with the same disagreement cost $D=33$.}
		\label{fig:models_and_annealing}
	\end{figure*}
	
	\section{Introduction}
	\label{sec:intro}
	
	Empirical networks reveal intricate patterns of cooperation, competition, and antagonism. Legislative collaboration and political debate \cite{Neal2020,konect:convote}, international alliances and conflicts \cite{Doreian2015}, and biochemical regulatory interactions \cite{Iacono2010} can all be represented as signed networks. Positive and negative links encode cooperative and antagonistic, or activating and inhibiting, interactions. Ising-based opinion-network models provide a framework for studying polarization and collective alignment \cite{Li2019,Baldassarri2023,Starnini2026}. Aref and Neal used optimal signed-network partitions to identify political coalitions \cite{ArefNeal2020}. Fontan and Altafini related frustration to government formation \cite{FontanAltafini2021}, and Kirkley \emph{et al.} examined structural balance and the prediction of unknown interaction signs \cite{Kirkley2019}. In regulatory networks, disagreement minimization helps identify balanced subnetworks for the analysis of monotone dynamics \cite{Iacono2010}. Facchetti \emph{et al.} identified multiple near-optimal arrangements in signed social networks, including valleys separated by barriers associated with internally coherent communities \cite{Facchetti2012}.
	
	Assigning binary states to network nodes maps signed interactions onto an Ising Hamiltonian, whose minimization is equivalent to minimizing weighted disagreement. Originally introduced to describe magnetism, the Ising model underlies studies of phase transitions \cite{Goldenfeld}, disordered systems \cite{Greenblatt2010}, spin glasses, and frustration \cite{SK1,SK2,Nishimori2001,BinderYoung1986}. Finding its minimum energy is NP-hard in general \cite{Barahona1982}, and many combinatorial problems admit Ising formulations \cite{Lucas_2014}. The resulting landscape describes favorable collective arrangements, their competing alternatives, and the frustration that prevents simultaneous satisfaction of all constraints. Comparing multiple arrangements can reveal structural features that the best cost alone leaves unresolved. Different configurations can satisfy different subsets of interactions at the same cost.
	
	Such alternatives have value beyond structural characterization. Perturbing the couplings of a frustrated magnet can lift degeneracy, while alternative coalitions or balanced biological subnetworks can accommodate different alliances or regulatory interactions. When an application prioritizes particular interactions after optimization, a portfolio of competitive configurations can accommodate those priorities while preserving the original disagreement cost. Selecting from stored configurations avoids rerunning the optimizer. Drygala \emph{et al.} construct portfolios to optimize expected best performance under uncertain objectives~\cite{Drygala2025Portfolios}. We evaluate ensembles generated by nominal optimization.
	
	Conventional Ising optimization seeks low-energy configurations. Repeated runs of digital annealing from different initial conditions can require substantial resources to cover the low-energy landscape. Strongly correlated communities pose a particular challenge. Reorienting a community can reduce disagreement with its neighbors, even though individual spin reversals temporarily disrupt favorable internal interactions. Single-spin Metropolis--Hastings (MH) updates can encounter substantial barriers and become trapped in metastable configurations \cite{Young1997,MPV1987}. Collective-update optimizers can alleviate this difficulty by constructing group moves. Coherent Ising simulations have examined sampling of degenerate ground and low-energy states~\cite{Ng2022CIMSampling}. Quantum annealing studies have used Hamming separation to quantify near-optimal diversity~\cite{Mohseni2023DiverseQA}.
	
	Generating diverse low-energy configurations involves two distinct tasks. Once a low-energy configuration is found, additional configurations may be generated inexpensively through zero-energy single-spin flips, a process we refer to as neutral exploration. However, such moves cannot connect all configurations of equal energy. Discovering alternative regions of the energy landscape may require overcoming energy barriers or identifying suitable collective rearrangements. While collective moves can alleviate this difficulty, identifying which spins should move together can itself constitute a combinatorial search problem.
	
	Oscillator Ising machines (OIMs) allow collective rearrangements to emerge naturally from coupled continuous phase dynamics before the system is driven toward binary configurations, without explicitly identifying clusters or constructing collective spin updates \cite{OIM,Neumann}. Electronic and CMOS implementations have demonstrated applicability to benchmarks such as Max-Cut \cite{Energy3,Energy4}, motivating their development as potentially fast and energy-efficient analog architectures. Work on coherent Ising machines has also connected optimization performance to the evolving geometry of energy landscapes \cite{Yamamura2024Landscape}. Equal-cost oscillator equilibria can differ in stability~\cite{Bashar2023Stability}. Noise-injected analog Ising hardware has produced Boltzmann-like samples~\cite{Bohm2022StatisticalSampling}. A harmonic injection scheme configures OIMs as probabilistic-bit engines~\cite{Ekanayake2026PBitOIM}. Our earlier work \cite{Onder2026} introduced defect-healed selective oscillator annealing (DH--OIM+), which uses energy-based replica repopulation over several epochs and a final stage of local defect healing. Here we test this method in collectively frustrated systems and quantify reuse under new interaction priorities and coupling perturbations.
	
We compare DH--OIM+ with single-spin MH and an independent cluster-based optimizer, examining both optimization quality and solution diversity. We establish that oscillator annealing discovers low-energy configurations inaccessible through zero-energy single-spin flips from the archived MH solutions. We then evaluate the utility of these portfolios under new interaction priorities and changes to the coupling matrix, distinguishing the benefits of collective landscape exploration from those of inexpensive neutral exploration. Our findings motivate combining these mechanisms to generate reusable solution portfolios.
	
	\section{Models and Optimization Methods}
	\label{sec:model}
	
	\subsection{Signed Networks and Disagreement Minimization}
	\label{sec:opinion_network}
	We represent signed networks by symmetric couplings $J_{ij}$ and
	spins $s_i=\pm1$. Positive and negative couplings favor equal and
	opposite spins, respectively. Weighted disagreement is
	\begin{equation}
		D(\mathbf{s}) =
		\sum_{i<j}|J_{ij}|\frac{1-\operatorname{sgn}(J_{ij})s_i s_j}{2}.
		\label{eq:disagreement}
	\end{equation}
	For fixed $J$, minimizing $D$ is equivalent to minimizing
	the Ising energy
	\begin{equation}
		E(\mathbf{s})=-\sum_{i<j}J_{ij}s_i s_j
		=2D(\mathbf{s})-\sum_{i<j}|J_{ij}|.
		\label{eq:ising_energy}
	\end{equation}
	An odd-negative cycle illustrates frustration: its competing signs
	prevent simultaneous satisfaction. The frustrated-edge set is
	$\mathcal{F}(\mathbf{s})=\{(i,j):J_{ij}s_i s_j<0\}$ and can differ
	between equal-cost configurations. For empirical networks, the
	Hamiltonian abstracts static signed constraints from the dynamics
	of the underlying system.
	
	\subsection{Planted Block and Flock Models}
	\label{sec:pbm}
	\label{sec:flock_model}
	The two models isolate frustration within and between communities
	[Fig.~\ref{fig:models_and_annealing}(a)--(b)].
	
	\emph{Planted block model (PBM):}
	We use $B=4$ fully connected blocks of $N_b=50$ spins, so $N=200$.
	Within each block the planted pattern $s_i^\star=\pm1$ defines
	\begin{equation}
		J_{ij}^{\mathrm{intra}}=
		\frac{K_{ij}}{N_b}s_i^\star s_j^\star+
		\frac{\lambda W_{ij}}{\sqrt{N_b}},
		\label{eq:pbm_intra}
	\end{equation}
	with symmetric random $K_{ij}>0$ and disorder $W_{ij}=\pm1$.
	At $\lambda=0$, the planted pattern and its reversal are the
	ground states of an isolated block. We use $\lambda=1$.
	The 200 randomly selected interblock edges have
	$J_{ij}^{\mathrm{inter}}=J_{\mathrm{inter}}\epsilon_{ij}$,
	$\epsilon_{ij}=\pm1$. Other interblock couplings vanish.
	Increasing $J_{\mathrm{inter}}$ can favor collective reorientation
	or internal rearrangement.
	
	\emph{Flock model:}
	There are $N_p=40$ fully connected packs of $n_p=5$ spins, so $N=200$.
	Within pack $a$, $J_{ij}^{\mathrm{intra}}=J_{\mathrm{pack}}\xi_i\xi_j$
	with $J_{\mathrm{pack}}=5$ and a planted pattern $\xi_i=\pm1$.
	Both orientations $\tau_a=\pm1$ of $s_i=\xi_i\tau_a$ satisfy all
	intrapack bonds. The packs form a random four-regular graph with
	80 links. Each link $(a,b)$ carries a random sign $\eta_{ab}=\pm1$
	and three distinct microscopic edges with
	$J_{ij}^{\mathrm{inter}}=(J_{\mathrm{inter}}/3)\eta_{ab}\xi_i\xi_j$.
	In the coherent subspace,
	\begin{equation}
		E_{\mathrm{coh}}(\boldsymbol{\tau})=
		E_0-J_{\mathrm{inter}}
		\sum_{(a,b)\in\mathcal{E}_p}\eta_{ab}\tau_a\tau_b,
		\label{eq:flock_effective}
	\end{equation}
	where $\mathcal{E}_p$ contains the pack links and $E_0=-2000$
	is the intrapack ground-state energy summed over all packs.
	A single-spin reversal costs $2J_{\mathrm{pack}}(n_p-1)=40$
	in intrapack energy. A whole-pack reversal preserves that
	energy. Neither MH nor the oscillator search enforces pack coherence.
	Each model uses 30 independent disorder realizations at 11
	intergroup couplings from 0 to 10, with topology and signs
	fixed within each realization.
	
	\begin{table}[!t]
		\centering
		\caption{Annealing parameters for the PBM and flock models. The noise amplitude $K_n=\sqrt{2T_{\rm JN}}$ and the binarization strength $K_s$ vary linearly within each epoch. Temperature decreases linearly in both pure MH annealing and MH defect healing. The numbers of MH proposals are given per replica, and those of the cluster-based reference per independent restart. The reference uses geometric cooling followed by deterministic single-spin descent.}
		\label{tab:pbm_simulation_parameters}
		\small
		\input{tables/simulation_parameters.tex}
	\end{table}
	
	\subsection{Selective Oscillator Annealing}
	\label{sec:annealing_protocol}
	In the defect-healed selective oscillator Ising machine
	(\DHOIM{})~\cite{Onder2026}, spins are encoded in oscillator phases:
	\begin{equation}
		\dot{\phi}_i=-\sum_{j\ne i}J_{ij}\sin(\phi_i-\phi_j)
		-K_s(t)\sin(2\phi_i)+K_n(t)\zeta_i(t).
		\label{eq:oscillator_dynamics}
	\end{equation}
	Independent Gaussian white noises $\zeta_i$ are scaled by $K_n$,
	with effective temperature $T_{\mathrm{JN}}=K_n^2/2$. As noise
	decreases, second-harmonic locking $K_s$ confines phases near
	$0$ and $\pi$, with binary readout
	$s_i=\operatorname{sgn}(\cos\phi_i)$.
	At each of four epoch boundaries the 120 replicas are ranked by
	readout disagreement. The 40 surviving phase configurations
	are triplicated and their descendants evolve with independent
	noise. After the final repopulation, binarization is followed
	by a short single-spin MH anneal to heal residual defects
	[Fig.~\ref{fig:models_and_annealing}(c), Table~\ref{tab:pbm_simulation_parameters}].
	
	\begin{figure*}[!t]
		\centering
		\includegraphics[width=\linewidth]{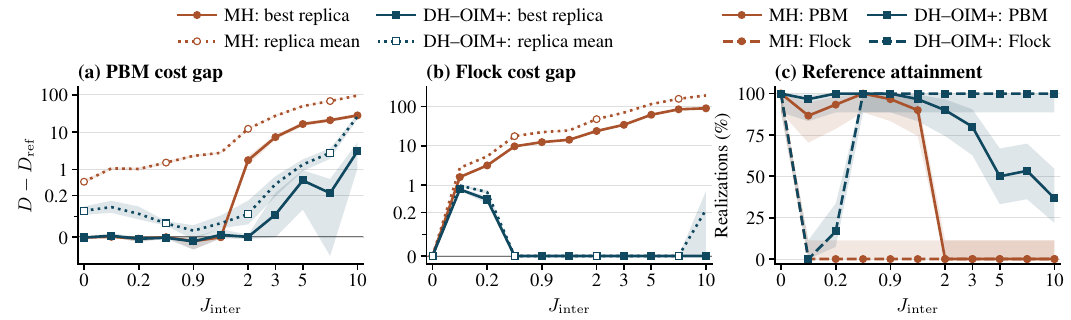}
		\caption{Optimization performance relative to the cluster-based heuristic reference $D_{\rm ref}$, evaluated over 30 disorder realizations per model. (a)--(b) Difference between the disagreement cost $D$ and the reference cost $D_{\rm ref}$, calculated for the best of 120 replicas (solid curves) and averaged over all replicas (dotted curves). Shaded bands show pointwise 95\% bootstrap confidence intervals over disorder realizations. The vertical scale is linear near zero and logarithmic away from zero. (c) Percentage of disorder realizations in which the best replica reaches or improves upon $D_{\rm ref}$, within a numerical tolerance of $10^{-6}$. Shaded bands show pointwise 95\% Wilson confidence intervals. Solid and dashed curves in (c) correspond to PBM and flock, respectively. The tested intergroup coupling values are displayed at equally spaced positions, irrespective of their numerical separation.}
		\label{fig:reference_competition}
	\end{figure*}
	
	\begin{figure*}[!t]
		\centering
		\includegraphics[width=\linewidth]{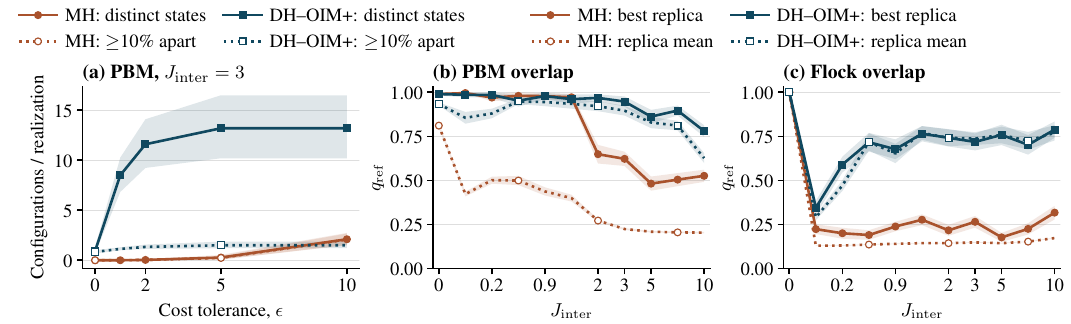}
\caption{Diversity of competitive configurations and their overlap with the cluster-based reference. Results are averaged over 30 disorder realizations, with 120 replicas per run. (a) Number of distinct PBM configurations at $J_{\mathrm{inter}}=3$ whose disagreement cost lies below or at $D_{\rm ref}+\epsilon$ (solid curves). Configurations related by global spin reversal are counted only once. Dotted curves count a subset of these configurations in which every pair differs by at least 10\% of the spins, even after global reversal. This subset is constructed greedily, giving a lower bound on the maximum number of mutually separated configurations. Shaded bands show 95\% bootstrap confidence intervals. (b)--(c) Spin overlap with the reference configuration, defined in Eq.~\eqref{eq:reference_overlap}, for the best replica (solid) and averaged over all replicas (dotted). Shaded bands show one standard error across realizations. Intergroup coupling values are plotted at equally spaced positions.}
		\label{fig:common_quality_diversity}
	\end{figure*}
	
	\subsection{Comparison and Reference Optimization}
	\label{sec:ref_const}
	MH runs~\cite{MH} start from independent random spin configurations.
	Single-spin flips have acceptance probability
	$P_{\rm acc}=\min(1,e^{-\Delta E/T_{\rm MH}})$ for an Ising
	energy change $\Delta E$.
	
	The independent cluster-aware Metropolis
	heuristic proposes single-spin, sparse-component,
	sparse-neighborhood, and whole-block or whole-pack reversals
	with probabilities $0.60$, $0.20$, $0.15$, and $0.05$ on the
	synthetic graphs. The sparse graph uses interblock bonds in PBM
	and effective interpack links in flock. Empirical proposals
	use the corresponding interaction graph. A reversal of the
	physical spins in $\mathcal C$ changes the full energy by
	\begin{equation}
		\Delta E_{\mathcal C}=
		2\sum_{i\in\mathcal C,\,j\notin\mathcal C}J_{ij}s_i s_j.
		\label{eq:cluster_energy_change}
	\end{equation}
	Each of 120 independent restarts uses $10^5$ proposals, cooling
	geometrically from $T=4$ to $0.01$ before deterministic single-spin
	descent. The minimum over restarts is the heuristic benchmark
	$D_{\mathrm{ref}}$.
	
	\section{Results}
	\label{sec:results}
	
	\subsection{Optimization under Collective Frustration}
	\label{sec:synthetic_results}
	
Varying the intergroup coupling probes the competition between the internal preferences of communities and their external interactions. For each disorder realization, we use the best-found cost $D_{\min}$ and the replica mean $\langle D\rangle$ to characterize the best configuration and the full output population, respectively. In PBM, MH and DH--OIM+ give similar minima for $J_{\mathrm{inter}}\lesssim1$. At stronger coupling, DH--OIM+ yields increasingly favorable costs relative to MH in both models [Fig.~\ref{fig:reference_competition}(a)--(b)]. At $J_{\mathrm{inter}}=10$, the mean best costs in PBM are 454.27 (MH), 429.39 (DH--OIM+), and 426.31 (cluster reference). In flock, DH--OIM+ reduces the mean best cost from 211.00 to 120.33, matching the reference at the same coupling. The reductions relative to MH are 5.5\% for PBM and 43.0\% for flock. The larger improvement in flock is consistent with the intrapack energy barriers to single-spin reversals.

DH--OIM+ matches the flock reference on average for $J_{\mathrm{inter}}\geq0.7$ (Fig.~\ref{fig:reference_competition}). In PBM, the cost gap relative to the cluster-based reference grows at strong interblock coupling. Nevertheless, at $J_{\mathrm{inter}}=10$, DH--OIM+ reaches or improves upon the reference in 11 of 30 realizations, versus none for MH. Selective oscillator annealing can thus compete with an optimizer equipped with explicit collective-update proposals without prescribing such moves. The comparison concerns solution quality under the tested protocols, which use different computational budgets.

At zero interpack coupling, all internally coherent pack orientations are energetically degenerate. Weak interpack coupling lifts this degeneracy, but the resulting small energy splittings may be difficult to resolve under the fixed annealing schedules. This may explain the sharp drop in reference attainment for both methods at \(J_{\mathrm{inter}}=0.1\).

The growing gap in PBM suggests that collective oscillator dynamics are particularly effective when the internal organization of communities remains robust. Strong interblock coupling in PBM can instead favor changes to the internal organization itself. Whether this difficulty can be mitigated by adapting the noise and binarization schedules to the changing interaction scales remains an interesting question for future work.
	
	\begin{figure*}[!t]
		\centering
		\includegraphics[width=\linewidth]{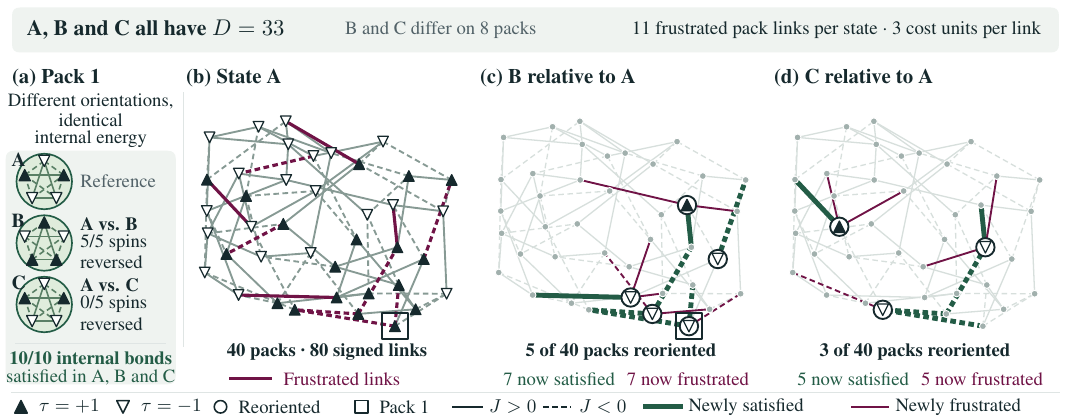}
\caption{Three distinct flock configurations at $J_{\mathrm{inter}}=3$ with equal disagreement cost $D=D_{\rm ref}=33$. The illustrated disorder realization (seed 025) is selected as representative based on the number of distinct configurations at the reference cost (17 from 120 \DHOIM{} replicas). (a) All five spins in pack 1 reverse between A and B, while none reverse between A and C. All ten internal bonds remain satisfied in each configuration. (b) Configuration A, expressed relative to the planted spin orientations. (c)--(d) Changes in pack orientations and interaction satisfaction relative to A. Thick green links become satisfied, thin magenta links become frustrated, and gray links retain their original satisfaction status. Solid and dashed links denote positive and negative couplings, respectively. Each configuration frustrates eleven interpack links, each contributing three units of disagreement cost.}
		\label{fig:coherent_flocks}
	\end{figure*}
	
	\subsection{Diversity at Comparable Optimization Quality}
	\label{sec:common_quality_diversity}
	Energetic agreement does not necessarily imply configurational
	agreement. We measure overlap with the independent reference as
	\begin{equation}
		q_{\mathrm{ref}}(\mathbf{s})=
		\frac{1}{N}\left|\sum_i s_i s_i^{\mathrm{ref}}\right|.
		\label{eq:reference_overlap}
	\end{equation}
	At zero intergroup coupling the overlap maximizes over independent
	group reversals. In PBM at $J_{\mathrm{inter}}=3$, the best-replica
	overlap rises from about 0.62 (MH) to 0.95 (DH--OIM+).
	In flock, DH--OIM+ can match the reference cost with overlap
	substantially below unity [Fig.~\ref{fig:common_quality_diversity}(b)--(c)].
	
	At a common cutoff $D\leq D_{\mathrm{ref}}+\epsilon$, we count
	distinct states modulo global reversal and estimate a lower bound
	on counts separated pairwise by at least 10\% of spins.
	For PBM at $J_{\mathrm{inter}}=3$ and $\epsilon=5$, DH--OIM+ yields
	13.20 distinct competitive configurations per realization versus
	0.27 for MH [Fig.~\ref{fig:common_quality_diversity}(a)].
	For flock at $J_{\mathrm{inter}}=3$, DH--OIM+ averages 17.43
	distinct states at the reference cost. MH yields none across the
	tested tolerance range. In the flock model, the mean number of distinct configurations at each method's best-found cost increases from 1.77 (MH) to 17.43 (DH--OIM+). In contrast, the mean reversal-invariant pairwise Hamming distance across the full replica population decreases from 0.436 (MH) to 0.109 (DH--OIM+). Thus, although oscillator annealing produces a less dispersed population, it yields substantially more distinct low-energy configurations. 
	
	Figure~\ref{fig:coherent_flocks} shows three saved flock states at $D=D_{\mathrm{ref}}=33$ that differ by up to eight pack orientations. The packs remain internally coherent, and the exchanged frustrated links leave the total cost unchanged. More importantly, these configurations admit no zero-energy single-spin flips. Nevertheless, collective pack reversals can connect distinct configurations without changing the total energy. Thus, a landscape that appears disconnected under single-spin moves can possess a connected structure in terms of collective degrees of freedom. Oscillator dynamics offer a means of exploring such collective configurations without prescribing the corresponding spin updates.
	
	In PBM, the coupling construction precludes vanishing local fields, ruling out neutral single-spin exploration altogether. In empirical networks, by contrast, neutral single-spin flips can provide an inexpensive means of proliferating equal-energy configurations, as we examine below.
	
	\begin{table*}[!t]
		\centering
		\caption{Optimization performance on six empirical signed networks. For each of 30 independent trials, we calculate the minimum and mean disagreement costs among 120 replicas. The reported values are averaged over these trials. $\Delta_{\rm mean}$ denotes the percentage reduction in replica-mean cost relative to MH. The heuristic reference $D_{\rm ref}$ is the lowest disagreement cost obtained from 120 independent runs of the cluster-based optimizer.}
		\label{tab:empirical}
		\small
		\input{tables/empirical_optimization.tex}
	\end{table*}

	\begin{table*}[!t]
		\centering
\caption{Properties of distinct configurations at the common best-observed disagreement cost $D_0$. For MH and \DHOIM{}, configurations are pooled from 30 independent trials with 120 replicas each. For the cluster-based reference (CBRef.), configurations are collected from 120 independent restarts. Interchangeable edges are interactions that are satisfied in some configurations and frustrated in others. Zero stability denotes the mean percentage of nonisolated spins with vanishing local stability,  $\lambda_i=s_i\sum_j J_{ij}s_j=0$, calculated by giving equal weight to each distinct configuration. Fixed pairs denotes the percentage of spin pairs within the same connected component whose relative orientation $s_i s_j$ remains unchanged across all stored configurations.}
		\label{tab:archive_structure}
		\small
		\setlength{\tabcolsep}{4pt}
		\input{tables/structural_flexibility.tex}
	\end{table*}

	\subsection{Alternative Decompositions of Empirical Networks}
	\label{sec:empirical}
	The six empirical networks have fixed couplings. We use 30 independent trials with 120 replicas per method. Table II shows essentially identical costs on the Senate and House co-sponsorship networks~\cite{NealCongressData2020}. Best costs also agree on congressional debate~\cite{NDSVUCongress2021} and Correlates of War (COW)~\cite{ArefSignedNetworksData2017}, but DH--OIM+ reduces replica-mean costs by 35.46\% and 42.29\%, respectively. The biological networks~\cite{Oda2005,Oda2004,ArefSignedNetworksData2017} show smaller optimization gains. For EGFR and macrophage, our best-observed disagreement costs of 193 and 332 coincide with the exact frustration indices established in previous studies~\cite{ArefWilson2019,ArefMasonWilson2020}.
	
	We pool configurations at the common best-observed cost $D_0$. Equality of spin products on all observed edges identifies configurations up to independent connected-component reversals. All three methods recover identical sets on the four political networks. DH--OIM+ yields 3,600 distinct patterns on each biological network, compared with 62 (EGFR) and two (macrophage) for MH. These counts describe the observed portfolios (Table III). The total multiplicity of mathematical optima remains unknown. The two methods identify the same 293 interchangeable edges on EGFR. On macrophage, DH--OIM+ increases this count from 228 to 568 and reduces the fraction of fixed relative spin assignments.
	
	Despite the large differences in solution multiplicity, the two methods yield similar fractions of spins with zero local stability (Table III). This raises the question of whether the larger portfolios could simply be generated through zero-energy single-spin flips starting from the MH solutions. For networks with unit-magnitude couplings, the local field $h_i=\sum_j J_{ij}s_j$ is necessarily nonzero at vertices of odd degree. Their relative spin orientations within each connected graph component therefore remain invariant under any sequence of zero-energy single-spin flips.
	
	Using these invariants, we identify at least 164 and 1,205 distinct equal-energy regions in the DH--OIM+ portfolios of EGFR and macrophage, respectively, that cannot be reached from any of the archived MH solutions through zero-energy single-spin flips. These are lower bounds on the number of such regions, since configurations sharing the same invariants need not be connected by neutral moves. Collective landscape exploration thus provides access to alternative decompositions beyond those obtainable by locally exploiting degeneracy in the MH solutions.

	\begin{figure*}[!tp]
		\centering
		\includegraphics[width=\linewidth]{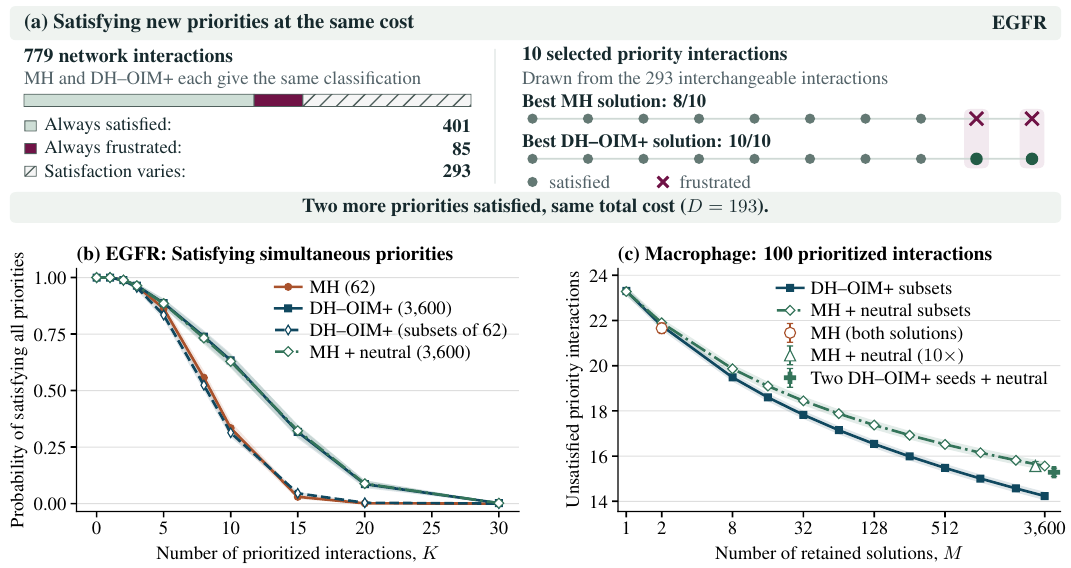}
\caption{Accommodating new interaction priorities without changing the couplings or the original disagreement cost $D_0$. (a) Example of ten prioritized interactions in EGFR. (b) Probability of finding a configuration that satisfies all $K$ interactions randomly selected from the 293 interchangeable edges in EGFR. We compare the original MH and \DHOIM{} portfolios, random subsets of 62 \DHOIM{} configurations, and an expanded MH portfolio generated through zero-energy single-spin flips. (c) Mean number of unsatisfied priorities in the best available configuration when 100 interactions are randomly selected from the macrophage network. The horizontal axis gives the number $M$ of retained configurations. The triangle shows the result of tenfold longer neutral exploration starting from the two MH configurations, while the plus symbol shows neutral exploration starting from two randomly selected \DHOIM{} configurations with the original exploration budget. Both markers correspond to $M=3{,}600$ and are slightly displaced for visibility. Results for smaller portfolios are calculated exactly by averaging over uniformly selected subsets. All methods are evaluated using the same 1,000 random priority sequences per network. Results from neutral exploration are additionally averaged over 30 independently generated portfolios. Shaded bands show pointwise 95\% confidence intervals, obtained using Student-$t$ intervals for the original portfolios and 4,000 bootstrap draws over both priority sequences and independently generated portfolios for neutral exploration.}
		\label{fig:protected_interactions}
		\par\medskip
		\centering
		\includegraphics[width=\linewidth]{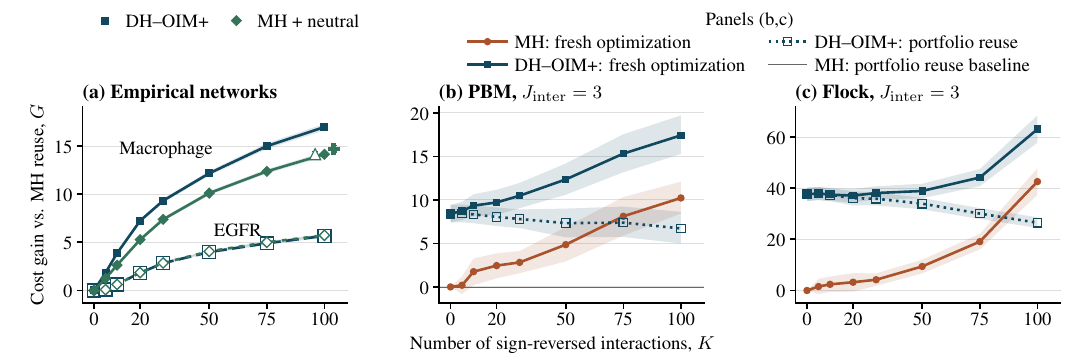}
\caption{Portfolio reuse after reversing the signs of $K$ randomly selected interactions. All costs are expressed relative to the best cost obtainable from the original MH portfolio, $G(K)=D_{\mathrm{MH,reuse}}(K)-D(K)$, so that positive values indicate improvement. (a) Comparison of \DHOIM{} portfolios and MH portfolios expanded through zero-energy single-spin flips for EGFR (dashed) and macrophage (solid). All stored configurations have the same original cost $D_0$. The triangle and plus symbols correspond to the two additional neutral exploration experiments described in Fig.~\ref{fig:protected_interactions}(c). Results are averaged over 1,000 sequences of sign reversals per network and, for neutral exploration, over 30 independently generated portfolios. (b)--(c) Comparison of portfolio reuse and fresh optimization for PBM and flock at $J_{\mathrm{inter}}=3$, averaged over 30 disorder realizations. For each method, we either select the best of 120 previously stored configurations or optimize 120 new replicas using the modified couplings. The vertical separation between the corresponding curves gives the cost penalty of avoiding renewed optimization. Shaded bands show pointwise 95\% confidence intervals. In (a), these are obtained using paired Student-$t$ intervals for fixed portfolios and 4,000 bootstrap draws over random selections of sign-reversed interactions and independently generated portfolios for neutral exploration. In (b)--(c), intervals are obtained from 20,000 paired bootstrap draws over disorder realizations.}
		\label{fig:synthetic_reuse}
	\end{figure*}

	\subsection{Portfolio Utility under New Interaction Priorities}
	\label{sec:portfolio_utility}
	
Suppose that after optimization, a subset $\mathcal{B}$ of $K$ interactions is assigned higher priority. Given a portfolio $\mathcal{P}$ of configurations at the same cost $D_0$, we select the configuration that satisfies the largest number of these interactions. The minimum number of unsatisfied priorities is
\begin{equation}
	L_{\mathcal{P}}(\mathcal{B})=
	\min_{\mathbf{s}\in\mathcal{P}}
	|\mathcal{F}(\mathbf{s})\cap\mathcal{B}|.
	\label{eq:protected_interactions}
\end{equation}
Neither the couplings nor the original objective is modified, and no further annealing is required.

Both EGFR portfolios identify the same 293 interactions whose satisfaction varies across stored configurations. However, they differ in which combinations can be satisfied simultaneously. Figure~\ref{fig:protected_interactions}(a) illustrates this for ten selected priorities: the best available MH configuration satisfies eight, whereas the DH--OIM+ portfolio contains a configuration satisfying all ten at the same cost $D_0=193$.

We quantify this capability by randomly selecting $K$ of the 293 interchangeable interactions and measuring the probability that at least one stored configuration satisfies all of them. For $K=10$, this probability increases from 33.4\% (MH) to 63.4\% (DH--OIM+) [Fig.~\ref{fig:protected_interactions}(b)]. For macrophage, we instead fix $K=100$, selecting priorities uniformly from the entire network, and vary the number $M$ of retained configurations. Figure~\ref{fig:protected_interactions}(c) shows the exact average over uniformly selected subsets of size $M$, both for the DH--OIM+ portfolio and for portfolios generated through neutral exploration of the MH solutions. For the neutral-exploration curve, we also average over independently generated portfolios. The complete DH--OIM+ portfolio satisfies 7.42 more prioritized interactions on average than the two-member MH portfolio.

Randomly restricting the DH--OIM+ portfolios to the sizes of the corresponding MH portfolios eliminates their advantage in these tests. This demonstrates the importance of retaining a sufficiently large number of competitive configurations. However, portfolio size alone does not characterize the utility of a portfolio.

To investigate the contribution of local degeneracy, we generate 30 independent portfolios of 3,600 distinct configurations for each biological network by performing random zero-energy single-spin flips starting from the archived MH solutions, updating the local fields after each reversal. For EGFR, this procedure increases the probability of satisfying all ten priorities to 62.9\%, nearly matching DH--OIM+. For macrophage, the mean number of unsatisfied priorities decreases from 21.66 to 15.56, compared with 14.24 for DH--OIM+. Even after increasing the neutral exploration budget tenfold, the resulting portfolios leave 1.33 more prioritized interactions unsatisfied on average than equally sized DH--OIM+ portfolios (95\% paired confidence interval: $[1.23,1.43]$).

Thus, while inexpensive neutral exploration can substantially enhance portfolio utility, its effectiveness depends on the regions of the energy landscape available for exploration. The macrophage results demonstrate the additional value of discovering distinct low-energy regions beyond increasing portfolio size alone.	
	
	\subsection{Portfolio Reuse under Changing Interactions}
	\label{sec:sign_reversals}
	\label{sec:fresh_comparison}
We now modify the optimization problem itself by reversing the signs of $K$ randomly selected interactions $\mathcal{B}$, while preserving their magnitudes and the network topology. Under the revised coupling matrix $J'$,
\begin{equation}
	D_{J'}(\mathbf{s})=D_J(\mathbf{s})+
	\sum_{(i,j)\in\mathcal{B}}J_{ij}s_i s_j.
	\label{eq:revised_disagreement}
\end{equation}
Instead of repeating optimization, we evaluate the stored configurations under $J'$ and select the one with the lowest revised cost, $D_{\mathrm{adapt}}(J',\mathcal{P})=\min_{\mathbf{s}\in\mathcal{P}}D_{J'}(\mathbf{s})$. With stored costs and edge products, this requires $\mathcal{O}(MK)$ arithmetic operations for $M$ configurations.

For empirical networks, we first compare portfolios containing only configurations at the original best-observed cost $D_0$. At $K=100$, DH--OIM+ achieves adapted costs lower than MH by 5.67 for EGFR and 16.97 for macrophage [Fig.~\ref{fig:synthetic_reuse}(a)]. The identical COW portfolios perform equally well. Including configurations with original costs up to $D_0+5$ eliminates the DH--OIM+ advantage on EGFR.

As in the preceding section, neutral exploration of the archived MH solutions recovers nearly all the DH--OIM+ advantage on EGFR. For macrophage, however, the mean adapted cost decreases from 382.50 to 368.36 through neutral exploration, compared with 365.53 for DH--OIM+ at the same portfolio size of 3,600 configurations. Increasing the neutral exploration budget tenfold reduces this cost only marginally, to 368.35.

To examine the importance of the configurations from which neutral exploration begins, we repeat the macrophage experiment using two randomly selected DH--OIM+ configurations instead of the two MH configurations. Under the same exploration budget and portfolio size, the mean adapted cost decreases further to 367.80. The choice of initial configurations therefore influences the utility of portfolios generated through neutral exploration.

For PBM and flock at $J_{\mathrm{inter}}=3$, we additionally perform fresh optimization under $J'$. For each method, we compare the best cost among 120 stored configurations with the best cost among 120 freshly optimized configurations. Their difference, $\Delta D_{\mathrm{reuse}}=D_{\mathrm{adapt}}-D_{\mathrm{fresh}}$, quantifies the cost of avoiding renewed optimization. Figure~\ref{fig:synthetic_reuse}(b)--(c) presents cost reductions relative to MH portfolio reuse. The vertical separation between fresh optimization and portfolio reuse for each method therefore gives its reuse penalty. This penalty generally increases with $K$. Nevertheless, DH--OIM+ achieves lower disagreement costs than MH with both fresh optimization and portfolio reuse.

These results suggest a complementary strategy for generating reusable portfolios: collective oscillator dynamics to discover distinct low-energy regions, followed by inexpensive neutral exploration to generate additional configurations within those regions.	
	
	\section{Conclusions}
	\label{sec:conc}
Selective oscillator annealing approaches or matches cluster-based optimization under strong collective frustration without explicitly constructing collective spin updates. Beyond energy minimization, our results distinguish two complementary tasks: discovering distinct low-energy regions and generating additional configurations within them. While inexpensive neutral exploration nearly reproduces oscillator portfolio utility in EGFR, discovering alternative regions provides additional utility in macrophage. Combining collective landscape exploration with local exploitation of degeneracy offers a route toward reusable solution portfolios in analog and neuromorphic computing for systems with evolving constraints and priorities.

\section*{Code and Data Availability}

The simulation code, network instances, and numerical data supporting this study will be made publicly available at \url{https://github.com/aydinCkeser/OIM-Solution-Portfolios}.
	
	\section*{Acknowledgment}
	This work was supported by the TÜBİTAK 2232-A International Fellowship for
	Outstanding Researchers Program (Project No. 124C530), under which the authors received support. The numerical calculations reported
	in this paper were performed at TÜBİTAK ULAKBİM, High Performance and Grid
	Computing Center (TRUBA resources). All responsibility for the content of
	the publication rests with the authors and is not scientifically
	endorsed by TÜBİTAK.
	The authors used OpenAI ChatGPT for manuscript drafting and scientific presentation, and OpenAI Codex to assist with data analysis, reproducibility checks,  and LaTeX preparation.The authors reviewed and verified the manuscript content and take full responsibility for its scientific accuracy and integrity.

	\bibliographystyle{IEEEtran}
	\bibliography{PBM_OIM}
	
\end{document}

%% file: tables/simulation_parameters.tex
\begin{tabular}{lc}
\hline
Parameter & Value \\
\hline
Spins & $200$ \\
Realizations per model / couplings & $30/11$ \\
Replicas per method and realization & $120$ \\
Survivors per epoch & $40$ \\
Annealing steps per epoch & $(3,3,4,4)\times10^5$ \\
Settling steps per epoch & $(0,0,0,0)$ \\
Time steps $\Delta t$ & $(0.001,0.01,0.01,0.05)$ \\
$T_{\rm JN}$ at epoch boundaries & $(0.7,0.5,0.3,0.2,0.1)$ \\
$K_s$ at epoch boundaries & $(0,0.4,0.6,0.8,0.8)$ \\
Healing MH proposals / temperature & $10^4,\, 0.2\to0.1$ \\
Pure MH proposals / temperature & $1.2\times10^5,\, 0.7\to0.1$ \\
Cluster-reference restarts & $120$ \\
Cluster proposals / temperature & $10^5,\, 4\to0.01$ \\
\hline
\end{tabular}

%% file: tables/empirical_optimization.tex
\begin{tabular}{lrrrrrrrr}
\hline
\multicolumn{4}{c}{} & \multicolumn{2}{c}{Mean best cost}
  & \multicolumn{2}{c}{Replica-mean cost} & \\
\cline{5-6}\cline{7-8}
Network & Nodes & Edges & $D_{\rm ref}$ & MH & \DHOIM & MH & \DHOIM
  & $\Delta_{\rm mean}$ (\%) \\
\hline
S97 Senate & 101 & 2073 & 435 & 435.00 & 435.00 & 435.01 & 435.52 & $-0.12$ \\
H94 House & 445 & 19503 & 3073 & 3073.00 & 3073.00 & 3073.15 & 3073.61 & $-0.02$ \\
Congress debate & 220 & 521 & 18 & 18.00 & 18.00 & 27.89 & 18.00 & 35.46 \\
COW & 151 & 1247 & 45 & 45.00 & 45.00 & 77.98 & 45.00 & 42.29 \\
EGFR & 329 & 779 & 193 & 193.10 & 193.00 & 198.76 & 193.00 & 2.90 \\
Macrophage & 678 & 1425 & 332 & 334.17 & 332.00 & 344.13 & 332.00 & 3.52 \\
\hline
\end{tabular}

%% file: tables/structural_flexibility.tex
\begin{tabular}{lrrrrrrrrrr}
\hline
\multicolumn{2}{c}{} & \multicolumn{3}{c}{Distinct patterns}
  & \multicolumn{2}{c}{Interchangeable edges}
  & \multicolumn{2}{c}{Zero stability (\%)}
  & \multicolumn{2}{c}{Fixed pairs (\%)} \\
\cline{3-5}\cline{6-7}\cline{8-9}\cline{10-11}
Network & $D_0$ & MH & \DHOIM & CBRef. & MH & \DHOIM & MH & \DHOIM & MH & \DHOIM \\
\hline
S97 Senate & 435 & 1 & 1 & 1 & 0 & 0 & 0.00 & 0.00 & 100.0 & 100.0 \\
H94 House & 3073 & 3 & 3 & 3 & 131 & 131 & 0.30 & 0.30 & 99.1 & 99.1 \\
Congress debate & 18 & 4 & 4 & 4 & 4 & 4 & 0.91 & 0.91 & 98.2 & 98.2 \\
COW & 45 & 24 & 24 & 24 & 11 & 11 & 2.21 & 2.21 & 89.2 & 89.2 \\
EGFR & 193 & 62 & 3600 & 6 & 293 & 293 & 16.32 & 16.62 & 22.9 & 22.9 \\
Macrophage & 332 & 2 & 3600 & 3 & 228 & 568 & 15.71 & 16.83 & 54.6 & 16.8 \\
\hline
\end{tabular}